# Anomalous Quantum Griffiths Singularity in Nanocrystalline $Nb_{2.5}Sn$ Thin Films

**Mahesh Poojary[#] & Sangita Bose***

**School of Physical Sciences, UM-DAE Centre for Excellence in Basic Sciences, Kalina Campus of University of Mumbai, Santacruz (E), Mumbai - 400098, India.**

Correspondence to: [#]mahesh.poojary@cbs.ac.in [*]sangita@cbs.ac.in

## Abstract

Quantum phase transitions in superconducting thin films reveal how disorder and quantum fluctuations shape electronic ground states. Here, we study the magnetic field-tuned superconductor-insulator/metal transition in nanocrystalline $Nb_{2.5}Sn$ thin films of thickness between 11 – 13 nm (> coherence length ~ 4 nm). Transport measurements show a divergent critical exponent near the quantum critical point, indicating a quantum Griffiths singularity (QGS). Remarkably, the phase diagram reveals an anomalous evolution: the critical field changes non-monotonically with decreasing temperature in these relatively thick films. This behavior directly contrasts with the conventional boundary seen in other QGS-exhibiting superconductors. We attribute this unconventional trend to enhanced superconducting fluctuations manifested by a large decrease in the superfluid stiffness which is driven by intrinsic disorder of the films. These findings establish nanocrystalline $Nb_{2.5}Sn$ as a new platform for exploring QGS and reveal an anomalous manifestation of quantum criticality, broadening our understanding of fluctuation-driven superconducting phase transitions.

## Introduction

Quantum phase transitions (QPTs)[1,2] occur at zero temperature when a non-thermal control parameter such as magnetic field[3], disorder[4] or carrier concentration[5] drives a qualitative change in the ground state of a system. Unlike classical phase transitions, which are governed by thermal fluctuations,

QPTs are dominated by quantum fluctuations that persist even at finite temperatures through the so-called quantum critical regime[6,7,8]. Disordered superconductors provide a particularly rich platform to study such transitions, where the interplay between superconductivity, disorder, and fluctuations can lead to critical behavior[9,10,11,12,13]. A classic example is the magnetic field–tuned superconductor–insulator/metal transition (SIT/SMT) observed in strongly disordered two-dimensional (2D) superconductors such as $InO_x$ and TiN [3,14,15], where the system transforms from a superconductor to a bad metal or insulator at a characteristic field, $B_c$. In these systems, QPT is driven purely by quantum fluctuations and typically follows conventional power-law dynamical scaling with well-defined critical exponents. However, in a class of superconductors with lower disorder, $B_c$ is found to be temperature dependent[16]. This smears the transition into a line of critical points inducing a quantum Griffiths phase (QGP). Experimental evidence of QGP has been reported in many superconducting systems like three-monolayer Ga films [17], monolayer $NbSe_2$ [18], ion-gated crystalline ZrNCl and $MoS_2$[8], $LaAlO_3/SrTiO_3$(110) interface[19], ultrathin TiN thin films[20], Pb and Sn islands on graphene[16,21] *etc*. Recently it has also been reported in some systems which are 3D with regards to their macroscopic superconductivity, but their critical scaling near the transition often mimics 2D behavior[22,23]. Since 2D superconductors develop spatial inhomogeneities in the presence of disorder, superconducting Cooper pairs can form localized “puddles” that persist even after the global superconducting state has broken down[24,25,26]. Slow fluctuations between these puddles are believed to be key contributors to the QGP[27].

In most systems exhibiting QGP, $B_c$ increases with decreasing temperature (T), eventually diverging as $T$ tends to zero[17-21]. The dynamical exponents also diverge at zero temperatures which is another hallmark of the quantum Griffith singularity (QGS)[27]. There are however, two recent reports, one in ultrathin Pb films[28] and the other in LAO/KTO (110)[29] interfaces where $B_c$ is observed to pass through a peak and then decrease at low temperatures. This anomalous QGS was attributed to the strong spin–orbit interaction (SOI) in both these systems, which enhanced quantum fluctuations and modified the nature of the transition. These findings suggest that, although QGS may be viewed as a universal concept associated with infinite-randomness criticality[30,31], its experimental manifestation is highly material-dependent. Although it is believed to be governed by a subtle interplay among dimensionality, disorder, and fluctuation effects, exploring it in new superconducting platforms with distinct microscopic characteristics is expected to provide deeper insights into its origin.

Recently, structure-property relationships were explored in $Nb_xSn$ thin films[32], a classical A15 superconductor with intermediate spin-orbit coupling, well known for its high critical temperature and upper critical field in bulk form[33,34]. It was shown that stoichiometry-controlled disorder and granularity influence the superconducting ground states in $Nb_xSn$ thin films. A disorder-driven crossover to an insulating state emerged for Sn-rich films ($x = 2.5$) at thicknesses (t) below 13 nm (t > coherence length ~ 3 - 4 nm). Furthermore, structural and morphological characterizations revealed the nanocrystalline nature of the films, with notably wider intergranular regions in the thinnest Sn-rich samples. Interestingly, a pronounced suppression of the superfluid stiffness was observed in these films, indicating a substantial increase in superconducting fluctuations. Thus, thin, off-stoichiometric, nanocrystalline $Nb_xSn$ films appear to be an ideal platform for exploring disorder-driven quantum phase transitions, or QGS, in comparatively thicker films than have been explored previously.

In this work, we investigate the emergence of quantum Griffiths singularity in the off-stoichiometric $Nb_xSn$ thin films ($x = 2.5$) with varying thickness between 15 – 9 nm. The films were grown by DC magnetron sputtering using a Sn-rich $Nb_xSn$ target. Same composition was obtained in films across different thicknesses. For films with thickness (t) between 11 - 13 nm (t > coherence length ~ 3 - 4 nm), magneto-transport measurements show a magnetic field induced SIT/SMT which also depends on the field direction with respect to the transport current. Interestingly, the field-tuned SIT/SMT displays an anomalous phase boundary: the critical field extracted from magnetoresistance isotherms shifts downward with decreasing temperature, deviating strongly from the monotonic trend expected in conventional QGS systems. This anomalous evolution is further accompanied by a re-entrant behavior in the resistance versus temperature curves, reflecting the influence of superconducting fluctuations and nanoscale inhomogeneity in the films. Together, these observations establish nanocrystalline $Nb_{2.5}Sn$ thin films as a unique platform to explore fluctuation-driven and disorder-induced anomalous QGS, extending the scope of quantum critical behavior beyond the previously studied 2D and 3D superconductors.

# Results

## Re-entrant Superconductivity in $Nb_{2.5}Sn$ thin films

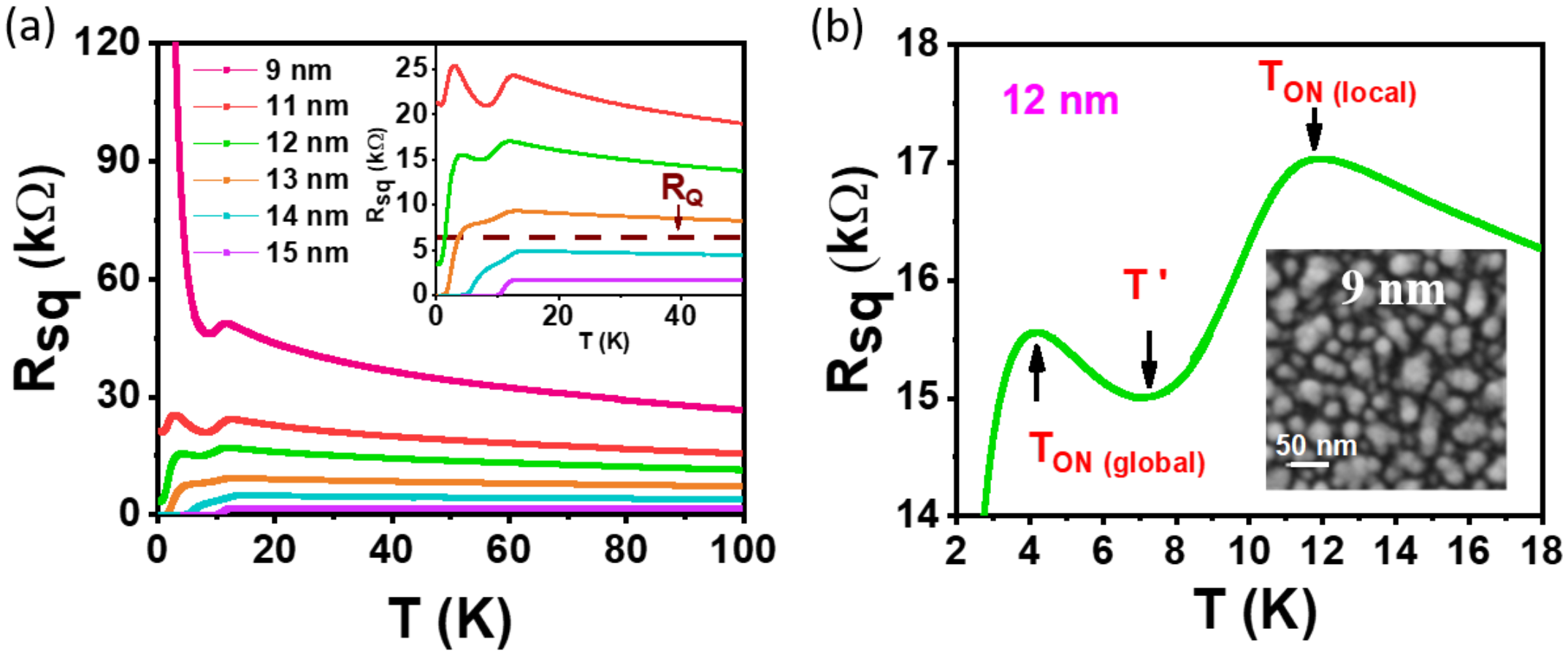

***Figure 1: (a) Temperature variation of $R_{sq}$ for the temperature range from 100 K down to 300 mK for films of varying thicknesses. The inset shows the zoomed plot of $R_{sq}(T)$ for films with thickness varying between 15 nm – 11 nm to highlight the decrease in $T_c$ with decreasing thickness. The dashed horizontal line represents the quantum resistance ($R_Q$). (b) Zoomed plot of $R_{sq}(T)$ for the 12 nm film but for a selected range of temperature to highlight the re-entrant behavior. Three distinct temperatures of $T_{ON}$ (local), $T_{ON}$ (global) and $T'$ can be identified. The inset shows the SEM image for a 9 nm film where small particles separated by the inter-granular region can be seen.***

We carried out temperature-dependent sheet resistance $R_{sq}$ (T) measurements on $Nb_{2.5}Sn$ thin films with thickness ranging between 15 nm to 9 nm. [Fig. 1(a)]. All films in this thickness range showed a negative temperature coefficient of resistance, with $R_{sq}$ increasing with decreasing temperature (Inset of Fig. 1(a)). A systematic evolution of transport properties with decreasing film thickness is observed: the normal-state resistance increases progressively, accompanied by a suppression of the superconducting transition temperature ($T_c$) (See inset of Fig. 1(a)). Notably, for the thinner films (< 14 nm), the temperature dependence of $R_{sq}$ exhibits a re-entrant behavior. As seen from Figure 1(b), a temperature $T_{ON(local)}$ can be identified where the temperature coefficient of resistance changes from negative to the positive for the first time. $R_{sq}$ drops and reaches a plateau at $T'$. Thereafter, the resistance rises slightly (~3 % for the 12 nm film) and finally a sharper drop in $R_{sq}$ is observed at $T_{ON(global)}$ showing the re-entrant behavior of superconductivity. Such reentrant features point toward the presence of strong superconducting fluctuations competing with localization effects and can be qualitatively understood within the framework of a granular and spatially inhomogeneous superconductor[35,36]. The granular nature of these $Nb_xSn$ thin films has been reported recently through their detailed morphological characterization[32] and can also be seen in the SEM image for the 9 nm film shown in the inset of Fig. 1(b), where small grains are well separated by distinct intergranular regions. For granular films, the film effectively behaves as an array of weakly coupled superconducting regions, where the dynamics are governed by the interplay between the superconducting phase difference and charge fluctuations. The system can be described by a Hamiltonian of the form[37,38], $H(\phi, Q) = E_c(Q/e^2) - E_J \cos\phi$ , where $\phi$ denotes the superconducting phase difference between neighboring regions and $Q$ represents the charge transferred between them. Here, $E_J$ is the Josephson coupling energy that promotes phase coherence, while $E_c = e^2/2C$ is the charging energy associated with the capacitance $C$ of the superconducting particles. The ratio $E_J/E_C$ determines the balance between phase coherence and charge localization[39,40]. In the $Nb_{2.5}Sn$ films studied herein, the formation of Cooper pairs within individual regions, combined with finite Josephson coupling, leads to a reduction in resistance as phase coherence begins to develop across the system at $T_{ON(local)}$. However, upon further lowering the temperature, phase fluctuations become increasingly important in the presence of disorder, and the influence of charging effects is enhanced. In the regime where $E_C \gtrsim E_J$, inter-granular phase coherence is suppressed despite the persistence of local superconductivity, resulting in the localization of Cooper pairs and a corresponding increase in resistance (For $T < T'$). At still lower temperatures, (at $T_{ON(global)}$), the suppression of thermal phase fluctuations allows Josephson coupling to progressively re-establish phase coherence across a percolative network of superconducting regions, leading to a subsequent decrease in resistance. This interplay between phase coherence and Coulomb blockade naturally gives rise to the observed re-entrant behavior which has also been reported earlier in other nanocrystalline and granular films[41,42,43]. Interestingly, this re-entrant behavior is not observed for thinner films (< 10 nm i.e., in the true 2D limit), wherein $R_{sq}$ increases monotonically upon cooling. This behavior indicates that the system has entered a strongly disordered regime where charging effects and localization dominate over Josephson coupling ($E_C \gg E_J$), preventing the establishment of global phase coherence even at the lowest temperatures. In this limit, superconducting correlations may persist only locally, while transport is governed by insulating behavior, consistent with a disorder-driven suppression of superconductivity.

## Emergence of multiple crossing points (MCP)

To further probe the nature of the superconductor-insulator transition (SIT), we performed systematic temperature and field-dependent $R_{sq}$ measurements on the 13 nm $Nb_{2.5}Sn$ film, with fields applied in both parallel (magnetic field, B parallel to the transport current) and perpendicular (magnetic field, B perpendicular to the transport current) orientations, down to 300 mK [Fig. 2 (a) – (d)]. The left panels (Fig. 2(a) & (c)) show the evolution of $R_{sq}(T)$ under different magnetic fields, while the right panels (Fig. 2(b) & (d)) display the corresponding isothermal magnetoresistance $R_{sq}(B)$.

For the parallel field configuration ($B_{||}$), the resistance isotherms exhibit a smooth evolution with increasing magnetic field, without any clear crossing point [Fig. 2(b)]. In contrast, under perpendicular magnetic fields ($B_{\perp}$), the behavior is markedly different. The $R_{sq}$ (T) curves evolve from a superconducting state at low fields into an insulating regime at high fields (~ 2 – 3 T) as seen in Figure 2(c). Correspondingly, the magnetoresistance isotherms do not collapse onto a single universal crossing point as typically seen in conventional field-tuned SIT but instead reveal a continuum of multiple crossing points (MCPs) as seen by the black squares in Figure 2(d). Thus, an extended crossing regime, spread across a finite field window, is observed.

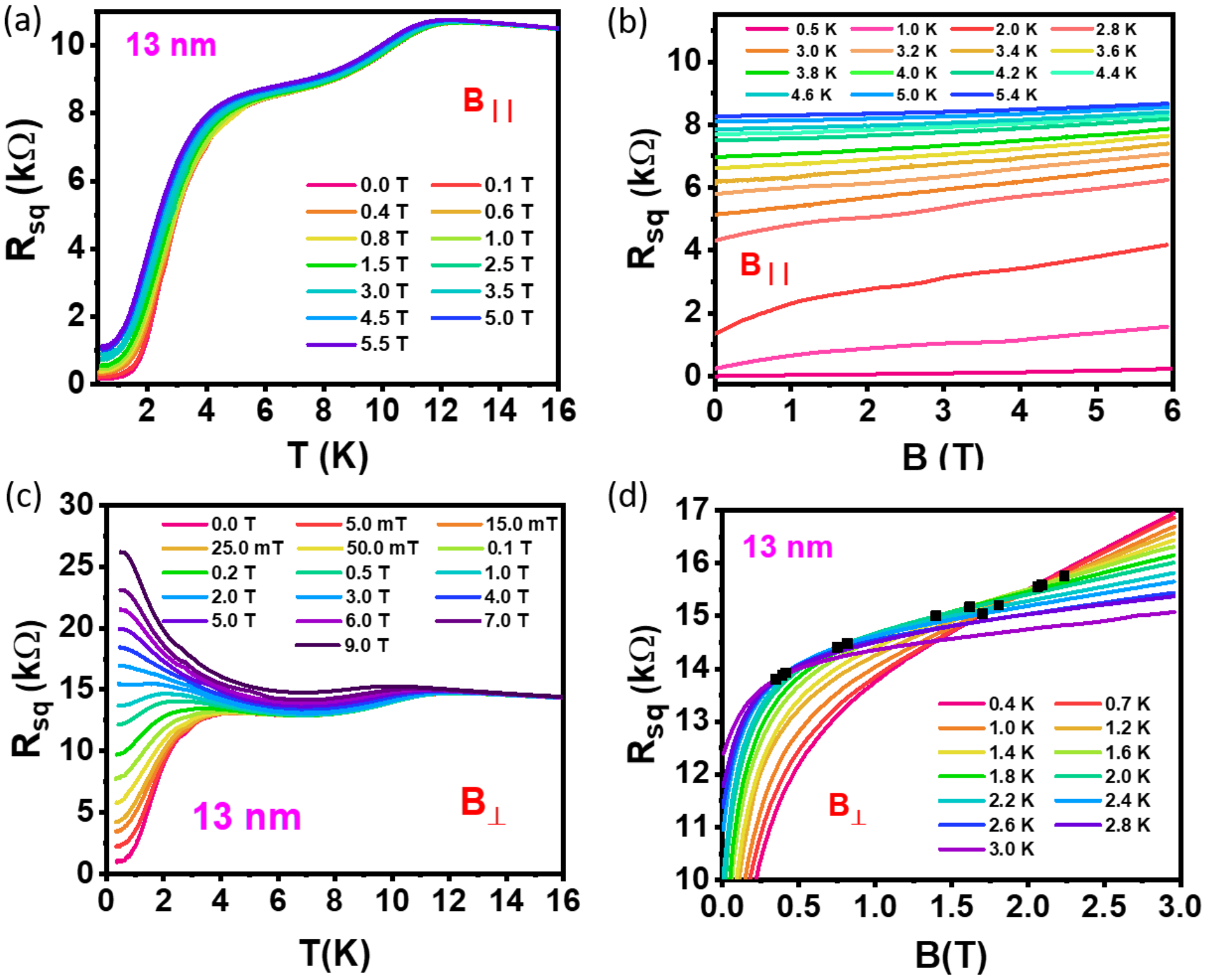

***Figure 2: (a) and (c) $R_{sq}(T)$ curves measured under varying parallel ($B_{//}$) and perpendicular ($B_{\perp}$) magnetic fields respectively. (b) and (d) magnetoresistance isotherms $R_{sq}$ (B) in parallel ($B_{//}$) and perpendicular ($B_{\perp}$) orientation respectively. The solid symbols in (d) denote the MCPs.***

The emergence of MCPs indicate that the system does not undergo a sharp QPT[1], but rather exhibits a distribution of local critical fields. This broadening reflects the coexistence of superconducting and insulating regions within the film and suggests that rare-region effects dominate the low-temperature transport. The observed behavior is similar to the quantum Griffiths singularity (QGS) reported in disordered superconducting films.

## Observation of Anomalous quantum Griffiths singularity

To gain deeper insight into the field-tuned SIT, we carefully analyzed the temperature-dependent magnetoresistance of the 13 nm thin film for $B_{\perp}$. The crossing positions extracted from adjacent isotherms (black squares in Fig. 2(d)) form an extended transition band ranging roughly from 0.3 T to 2.3 T. This deviation from the conventional single-point crossing picture is further illustrated in Fig. 3(a). The phase boundary, exhibits an anomalous downward curvature at low temperatures, pointing toward a non-trivial quantum critical behavior. To test whether the anomalous crossing originates from a QGS, we carried out a finite-size scaling (FSS) analysis around each effective crossing field. The resistance data were analyzed according to the general scaling form[44]:

$$R_{sq}(B,T) = R_c f[\lceil B - B_c \rceil t] \tag{1}$$

$$t = (T/T_0)^{-1/z\nu} \tag{2}$$

Here $R_c$ is the sheet resistance at the nominal critical field, $f$ is a scaling function with $f(0) = 1$. $z$ and $\nu$ denote the dynamical and correlation length exponents respectively. For each temperature group, the isotherms were rescaled with respect to the lowest available temperature, allowing the construction of scaling plots $R_{sq}(B)/R_c$ *vs* $|B-B_c|t$ [Figure S2 and S3 of supplementary information]. The scaling collapse is well preserved across a wide temperature window, confirming the applicability of the finite-size scaling framework. Effective values of the product $z\nu$ were extracted by plotting $ln(T/T_0)$ against the rescaling parameter $ln(t)$, yielding a slope corresponding to $z\nu$ [see supplementary information]. The evolution of $z\nu$ with magnetic field is displayed in Fig. 3(b) & (c). At high temperatures, $z\nu$ takes moderate values, but as the temperature is reduced, $z\nu$ grows rapidly and shows a clear divergence as the system approaches the critical field $B_c^{**}$. This divergent growth can be described by an activated scaling law of the form-

$$z\nu = C(B - B_c^{**})^{-\nu\psi} \tag{3}$$

Here, C represents a constant, while $\nu$ and $\psi$ correspond to the correlation length exponent and tunnelling exponent, respectively. $\nu = 1.2$ and $\psi = 0.5$ were used which is associated with 2D infinite-randomness quantum critical point (IRQCP) [45,46]. The activated scaling relation provides an excellent description of our experimental data, as illustrated by the solid blue fit in Fig. 3(b), from which we extract a characteristic critical field of $B_c^* = 2.46$ T. Furthermore, unlike conventional QGS where $z\nu$ typically diverges when approaching the insulating side, here the anomalous phase boundary causes the divergence to occur as the field is lowered toward the superconducting side. Such a reversal highlights the non-universal nature of disorder-dominated transitions in $Nb_{2.5}Sn$ films.

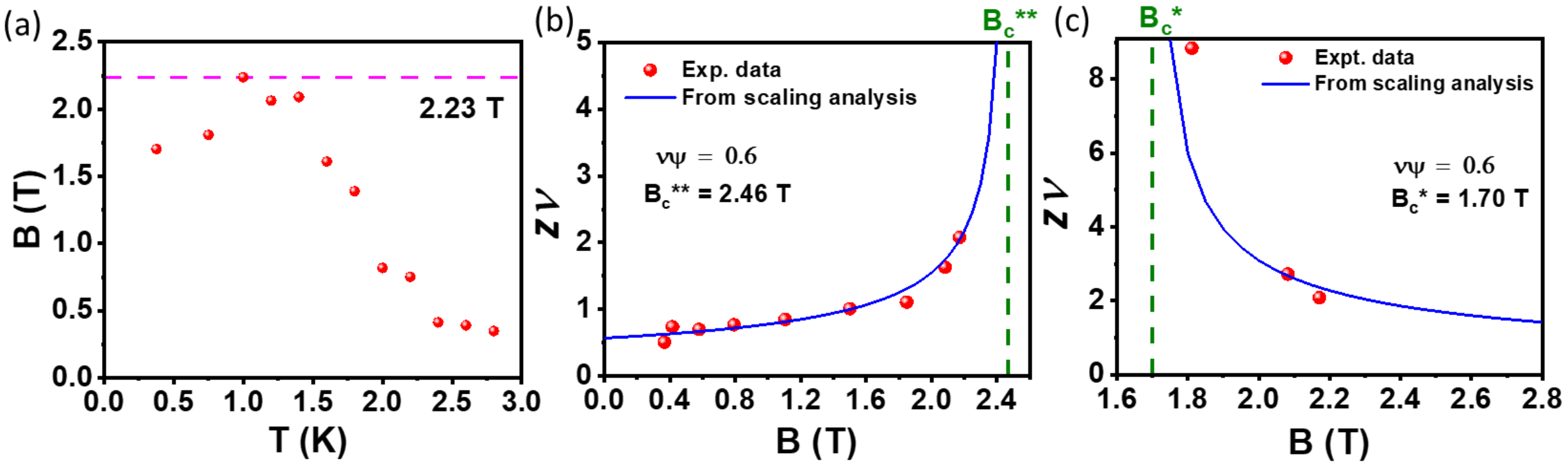

***Figure 3: Anomalous quantum Griffiths singularity (QGS) of superconductor–insulator transition (SIT) in 13 nm $Nb_{2.5}Sn$ film in perpendicular orientation (a) The MCPs from $R_{sq}(B)$ curves. The phase boundary shows a downward turn at lower temperatures. (b)-(c) Divergent behavior of critical exponent $z\nu$ as a function of magnetic field from scaling analysis.***

## Tuning of quantum critical point with film thickness

To further probe the nature of the disorder-driven quantum phase transition, we investigated a $Nb_{2.5}Sn$ thin film with reduced thickness (12 nm and 11 nm), where enhanced disorder and reduced thickness are expected to strengthen quantum fluctuation effects. In figure 4(a), the temperature dependence of sheet resistance, $R_{sq}(T)$ under various parallel fields ($B_{||}$) for the 12 nm film shows the magnetic field tuned SIT accompanied by the distinct re-entrant feature at low temperatures. Correspondingly, the isothermal magnetoresistance curves $R_{sq}(B)$, presented in Fig. 4(b), show multiple crossing points and reveal a broad transition window rather than a sharp critical point.

The phase boundary constructed from the crossing points of neighbouring $R_{sq}(B)$ curves demonstrate an anomalous suppression of the critical field $B_c$ as temperature decreases, particularly in the low-temperature regime [Fig. 4(c)]. Additionally, the scaling analysis of the critical exponent $z\upsilon$ highlights a pronounced divergence when approaching the quantum critical point at $B_c^*$ ~ 1.25 T [Fig. 4(d)], a hallmark of infinite-randomness criticality. Interestingly, with increasing disorder (reduced thickness and increased normal state $R_{sq}$), SIT was observed for the films also for the parallel magnetic field ($B_{||}$) orientation.

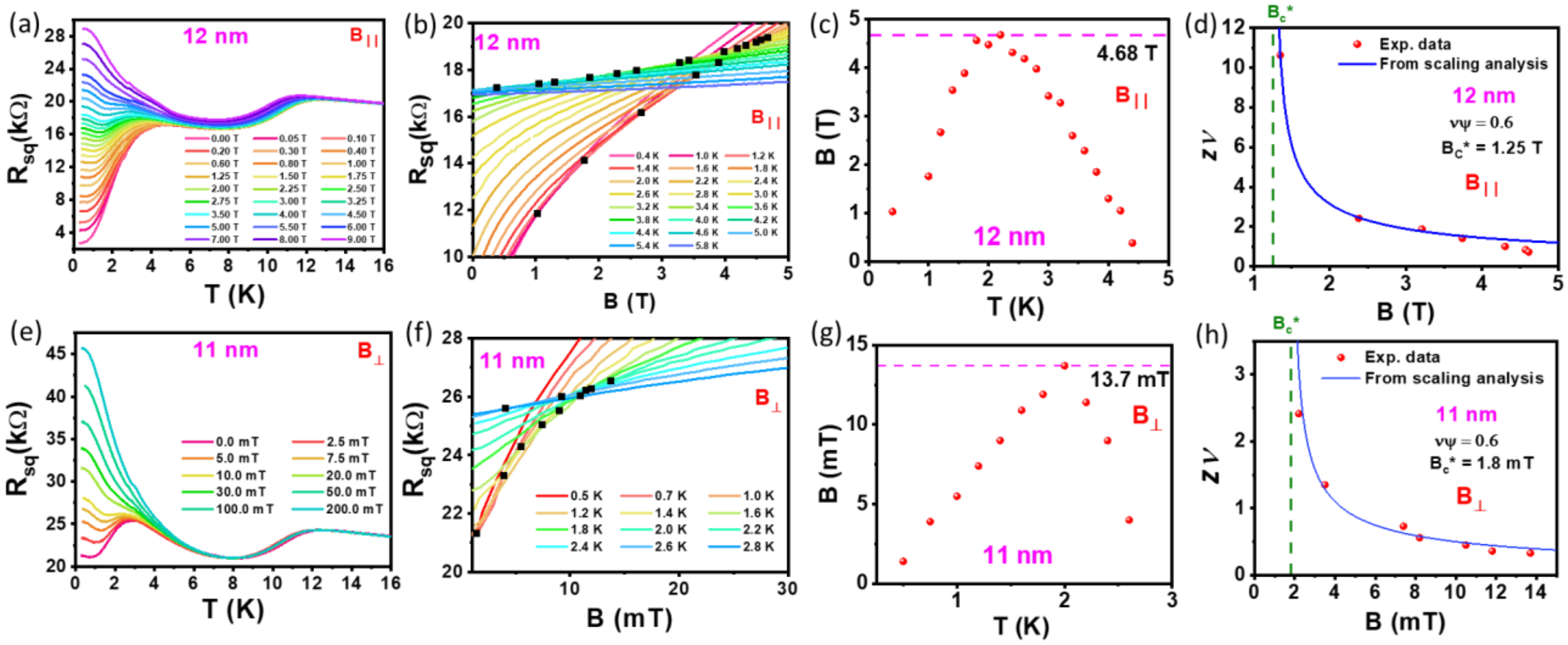

***Figure 4: Tuning of Anomalous quantum Griffiths singularity (QGS) in $Nb_{2.5}Sn$ films (a)&(e) $R_{sq}(T)$ curves under varying parallel magnetic fields for the 12 nm film and $R_{sq}(T)$ curves under varying perpendicular magnetic fields for the 11 nm film, respectively. (b) & (f) $R_{sq}(B)$ isothermal curves for the 12 nm film and the 11 nm film, respectively. Here, the black solid dots mark the crossing points ($B_c$). (c) & (g) The crossing points ($B_c$, T) obtained from the $R_{sq}(B)$ curves for the 12 nm film and the 11 nm film respectively. The phase boundary abnormally bends down at lower temperatures. (d) Scaling analysis of the 12 nm and the 11 nm $Nb_{2.5}Sn$ films wherein the critical exponent $z\nu \propto |B - B_c^*|^{-0.6}$.***

Upon further increasing the disorder (~11 nm thickness), the temperature variation of ($R_{sq}$) showed a plateau in resistance at low temperatures, with the resistance saturating at a value of approximately 20 kΩ, though the re-entrant behavior is clearly visible with the clear identification of $T_{ON(global)}$ and $T_{ON(local).}$ This film also exhibited a magnetic-field-induced SIT, although at extremely low magnetic fields, as shown in Figure 4(e). Similar to the other films, multiple crossing points (MCPs) and an anomalous phase boundary were observed (Figure 4(f)-(g)). Scaling analysis yielded a low critical field, $B_c^*$ of 1.8 mT as seen in Figure 4(h).

## Discussion

Having established that an anomalous phase boundary is observed in nanocrystalline $Nb_{2.5}Sn$ thin films for thicknesses between 11–13 nm, it is pertinent to note that films thicker than 13 nm do not exhibit any magnetic-field-driven SMT/SIT, whereas films thinner than 10 nm display insulating behavior even at zero magnetic field. Such an anomalous phase has so far been reported only in two other systems: 3–4 ML Pb films[28] and the LAO/KTO (110) interfaces[29]. In both cases, the films were in the true 2D limit and the origin of the anomalous phase was attributed to strong spin-orbit interaction (SOI), which modifies the effect of superconducting fluctuations on the electrical conductivity, as theoretically described by Larkin *et al.* In the presence of SOI, the Cooperon propagator is altered due to the opening of an additional triplet channel alongside the conventional singlet channel. Consequently, fluctuating Cooper-pair clusters are stabilized, leading to superconducting rare regions associated with this anomalous phase. However, it is worth mentioning that the SOI in $Nb_{2.5}Sn$ is expected to be moderate and may not be the primary driving force for anomalous QGS phase.

The $Nb_{2.5}Sn$ thin films (11 – 13 nm) are nanocrystalline in nature, with the grain size and grain size distribution decreasing as the film thickness decreases, as evident from the SEM images shown in the Fig. S1 of the supplementary information. Furthermore, the re-entrant superconducting behavior is observed only for films with thicknesses below 14 nm (inset of Fig. 1(a)), indicating that the intergranular regions become sufficiently prominent to reduce the Josephson coupling energy, thereby shifting $T_{ON(global)}$ to lower temperatures. The nanocrystalline nature of these films where small grains are separated by appreciable inter-granular region may also enhance superconducting fluctuations as has been shown in granular Al films[47, 48].

To investigate this further, the superfluid stiffness ($J_s$) of the films was measured using the two-coil mutual inductance technique, which probes the London penetration depth. As reported in Ref. [32], $J_s$ decreases appreciably with decreasing film thickness in $Nb_{2.5}Sn$ films. A film with thickness 23 nm exhibited a $J_s(0)$ value of approximately 8 K, suggesting that for thinner films, $J_s$ may become comparable to the superconducting energy gap. In this regime, phase fluctuations can significantly influence the superconducting properties[39] leading to the rare regions of superconducting islands (the schematic of the QGS phase observed in nanocrystalline films is shown in Fig. 5(a)). These rare regions give rise to the dynamical scaling behavior observed in these films leading to the infinite randomness quantum critical point. The phase diagram (B-T) becomes interesting where the phase boundary buckles when approaching the quantum critical point (Fig. 5(b)). Thus, our results demonstrate that the anomalous quantum Griffiths state (QGS) can be tuned through disorder and film thickness, both of which influence the microstructure of the films.

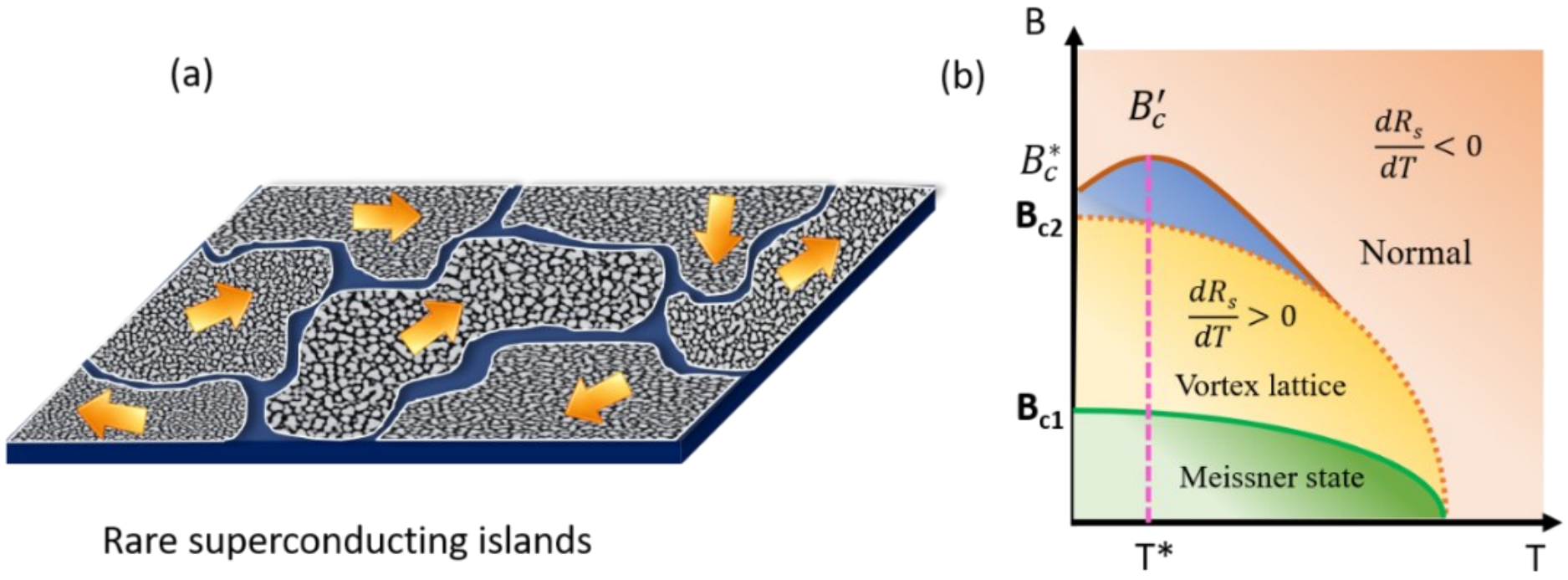

***Figure 5: (a) Schematic representation of the Anomalous Quantum Griffiths singularity observed in nanocrystalline $Nb_{2.5}Sn$ thin films. (b) Schematic of the B-T phase diagram. Here, $B_C^*$ signifies the infinite randomness quantum critical point. The anomalous phase boundary exists between ($B_C'$ - $B_C^*$).***

In summary, superconducting transitions in nanocrystalline $Nb_{2.5}Sn$ thin films with thicknesses between 11 – 13 nm and small grain sizes ($\sim 30 - 50$ nm) exhibit reentrant behavior. Two characteristic temperatures can be identified: $T_{\mathrm{ON}}^{\mathrm{local}}$, associated with the onset of superconductivity within individual $\mathrm{Nb}_{2.5}\mathrm{Sn}$ grains, and $T_{\mathrm{ON}}^{\mathrm{global}}$, corresponding to the establishment of global phase coherence as the superconducting grains become Josephson-coupled. Furthermore, these films exhibit a magnetic-field-induced superconductor–metal transition (SMT) - observed when magnetic field in perpendicular to the transport current. The phase boundary of the SMT displays anomalous behavior, with the critical field decreasing at lower temperatures. As the film thickness decreases, grain size decreases and the inter-grain spacing increases, SMT is also observed for magnetic fields applied parallel to the transport current. Notably, the critical field is reduced to as low as 1.8 mT for the thinnest film exhibiting SMT. Close to the quantum critical point, the critical exponent diverges for all films, indicating the presence of an anomalous quantum Griffiths singularity (QGS). This behavior is attributed to the nanocrystalline nature of the films which enhances the superconducting fluctuations with decreasing film thickness which manifests itself as low superfluid stiffness ($J_s \sim T_c$). Our results demonstrate that anomalous QGS in off-stoichiometric nanocrystalline $Nb_{2.5}Sn$ thin films (11-13 nm thick) is driven by enhanced superconducting fluctuations rather than spin-orbit coupling. The phenomenon is governed by granularity and structural disorder, offering a viable route to tune quantum critical behavior through intergranular coupling in an effective 2D regime. Thus, our work demonstrates that a conventional material that is a robust bulk superconductor can show rich and emergent quantum behaviour when disorder (off-stoichiometry) and nanoscale granularity are introduced.

# Methods

---

## $Nb_{2.5}Sn$ thin film growth and characterization

$Nb_{2.5}Sn$ thin films were grown using DC magnetron sputtering from a single target carried out in a custom-built chamber (M/s Excel Innovators and Integrators) on Si (100) substrate. Substrate temperature was kept at $800^0C$ and the deposition power was kept at 122 W. Prior to deposition, the chamber was evacuated to a base pressure of ~$2x10^{-6}$ mbar and the deposition process was performed at a working pressure of ~$4x10^{-3}$ mbar. The flow rate of Ar gas was fixed at 30 SCCM. Films with thickness between 15 – 9 nm was grown. The film thickness was measured using a KLA Tencor stylus profilometer.

The structural characterization of $Nb_{2.5}Sn$ thin films was conducted using a Rigaku Miniflex 600 X-ray diffractometer. The grain size was calculated as the coherently diffracting domain size from XRD peak broadening using the Debye-Scherrer formula after correcting for instrumental broadening. The surface morphology and elemental composition were analysed using scanning electron microscope (SEM) and energy dispersive X-ray analysis (EDX) using a field emission scanning electron microscope (Zeiss ultra FESEM Germany).

## Low temperature transport measurements

The superconducting transition temperature ($T_c$) of the films was measured using both dc transport and the electrodynamic (or the dynamic shielding response)[32,49] measurements. The dc transport measurements were performed using standard four-probe method with a Keithley 2400 sourcemeter. Hall measurements were carried on the $Nb_{2.5}Sn$ thin films deposited in a six-probe hall bar geometry using a shadow mask. All these measurements were carried out in a Cryogenics, UK cryogen-free system, capable of reaching temperatures of 300 mK and magnetic fields up to 9 T.

# Data Availability

The datasets generated during and/or analysed during the current study are available from the corresponding author on reasonable request.

# References

[1] Sondhi, S. L., Girvin, S. M., Carini, J. P. & Shahar, D. Continuous quantum phase transitions. Rev. Mod. Phys. 69, 315–333 (1997).

[2] Sachdev, S. Quantum Phase Transitions (Cambridge University Press, Cambridge, 1999).

[3] Yazdani, A. & Kapitulnik, A. Superconducting-insulating transition in two-dimensional a-MoGe thin films. Phys. Rev. Lett. 74,3037–3040 (1995).

[4] Marković, N., Christiansen, C. & Goldman, A.M. Thickness-magnetic field phase diagram at the superconductor-insulator transition in 2D. Phys. Rev. Lett. 81, 5217–5220 (1998).

[5] Wang, T. et al. Universal relation between doping content and normal state resistance in gate voltage tuned ultrathin $Bi_2Sr_2CaCu_2O_{8+x}$ flakes. Phys. Rev. B 106, 104509 (2022).

[6] Kapitulnik, A. and Kotliar, G. Anderson localization and the theory of dirty superconductors. Phys. Rev. Lett. 54, 473 (1985).

[7] Zhang, E. et al. Signature of quantum Griffiths singularity state in a layered quasi-one-dimensional superconductor. Nat. Commun. 9, 4656 (2018).

[8] Saito, Y., Nojima, T. & Iwasa, Y. Quantum phase transitions in highly crystalline two-dimensional superconductors. Nat. Commun. 9, 778 (2018).

[9] Sacépé, B. et al. Disorder-induced inhomogeneities of the superconducting state close to the superconductor-insulator transition. Phys. Rev. Lett. 101, 157006 (2008).

[10] Dubi, Y., Meir, Y. & Avishai, Y. Nature of the superconductor-insulator transition in disordered superconductors. Nat. 449, 876–880 (2007).

[11] Fisher, M. P. Quantum phase transitions in disordered two-dimensional superconductors. Phys. Rev. Lett. 65, 923 (1990)

[12] Finkel’stein, A. M. Suppression of superconductivity in homogeneously disordered systems. Physica B. 197, 636 (1994).

[13] Goldman, A. M. & Marković, N. Superconductor insulator transitions in the two-dimensional limit. Phys. Today 51, 39-44 (1998).

[14] Hebard, A. F. & Paalanen, M. A. Magnetic-field-tuned superconductor-insulator transition in two-dimensional films. Phys. Rev. Lett. 65, 927−930 (1990).

[15] Mason, N. & Kapitulnik, A. Dissipation effects on the superconductor- insulator transition in 2D superconductors. Phys. Rev. Lett. 82, 5341–5344 (1999).

[16] Han, X., Wu, Y., Xiao, H., Zhang, M., Gao, M., Liu, Y., Wang, J., Hu, T., Xie, X. & Di, Z. Disorder-Induced Quantum Griffiths Singularity Revealed in an Artificial 2D Superconducting System. Adv. Sci., 7, 1902849 (2020).

[17] Xing Y., Zhang H-M., Fu H-L., Liu H., Sun Y., Peng J-P., Wang F., Lin X., Ma X-C., Xue Q-K., Wang. J. & Xie X. C. Quantum Griffiths singularity of superconductor-metal transition in Ga thin films. Science 350, 6260, 542-545 (2015).

[18] Xing, Y., Zhao, K., Shan, P., Zheng, F., Zhang, Y., Fu, H., Liu, Y., Tian, M., Xi, C., Liu, H., Feng, J., Lin, X., Ji, S., Chen, Xi., Xue, Q-K. and Wang, J. Ising Superconductivity and Quantum Phase Transition in Macro-Size Monolayer $NbSe_2$. Nano Lett. 17 (11), 6802-6807 (2017).

[19] Shen, S. *et al.* Observation of quantum Griffiths singularity and ferromagnetism at the superconducting $LaAlO_3/SrTiO_3(110)$ interface. Phys. Rev. B 94, 144517 (2016).

[20] Yadav, S., Saravanan, M. P. & Sahoo, S. Emergence of quantum Griffiths singularity in disordered TiN thin films. Comm. Phys. 7(1), 215 (2024).

[21] Sun, Y. B., Xiao, H., Zhang, M., Xue, Z., Mei, Y., Xie, X., Hu, T., Di, Z. & Wang, Xi. Double quantum criticality in superconducting tin arrays-graphene hybrid. Nat. Commun. 9, 2159 (2018).

[22] Qi, S., Liu, Y., Wang, Z., Chen, F., Li. Q., Ji, H., *et. al.* Quantum Griffiths Singularity in a Three-Dimensional Superconductor to Anderson Critical Insulator Transition, Phys. Rev. Lett. **133**, 226001 (2024).

[23] Wang, Z. X., Jing, T. Y., Han, Z. Y., Gao, K. H., Songci, L. and Li, Z. Q. Quantum Griffiths singularity in three-dimensional MoTiN superconducting films. Phys. Rev. B 109, 224508 (2024).

[24] Sacépé, B., Feigel’man, M. & Klapwijk, T. M. Quantum breakdown of superconductivity in low-dimensional materials. Nat. Phys. 16, 734–746 (2020).

[25] Nikolić P. & Tešanović, Z. Cooper pair insulators and theory of correlated superconductors. Phys. Rev. B 83, 064501 (2011).

[26] Ghosal, A., Randeria, M. & Trivedi, N. Inhomogeneous pairing in highly disordered *s*-wave superconductors. Phys. Rev. B 65, 014501 (2001).

[27] Wang, Z., Liu, Y., Ji, C. & Wang, J. Quantum phase transitions in two-dimensional superconductors: a review on recent experimental progress. Rep. Prog. Phys. 87, 014502 (2024).

[28] Liu, Y., Wang, Z., Shan, P., Tang, Y., Liu, C., Chen, C., Xing, Y., Wang, Q., Liu, H., Lin, X., Xie, X. C. & Wang J., Anomalous quantum Griffiths singularity in ultrathin crystalline lead films. Nat. Commun. 10, 3633 (2019).

[29] Wang, B., Ying, G., Guo, L., Lin, Z., Liu, H. & Zeng, C. Effectively tuning the quantum Griffiths phase by controllable quantum fluctuations. Sci. Adv. 10(48), 1402 (2024).

[30] Pich, C., Young, A. P., Rieger, H. & Kawashima, N. Critical behavior and Griffiths-McCoy singularities in the two-dimensional random quantum Ising ferromagnet. Phys. Rev. Lett. **81**, 5916–5919 (1998).

[31] Vojta, T., Farquhar, A. & Mast, J. Infinite-randomness critical point in the two-dimensional disordered contact process. Phys. Rev. E **79**, 011111 (2009).

[32] Poojary, M., Bathula, V., Kumar, Y., Verma, A., Kadam, E. & Bose, S. Tuning of superconducting properties with disorder in $Nb_xSn$ nanocrystalline thin films, J. Alloys. Compd. 1058, 186937 (2026).

[33] Matthias, B. T., Geballe, T. H., Geller, S. & Corenzwit, E. Superconductivity of $Nb_3Sn$. Phys. Rev. 95, 1435 (1954).

[34] Godeke, A. Properties of $Nb_3Sn$ and their variation with A15 composition, morphology and strain state. Supercond. Sci. Technol. 19, R68 (2006).

[35] Bose, S. & Ayyub, P. A review of finite size effects in quasi-zero dimensional superconductors. Rep. Prog. Phys. 77, 116503 (2014).

[36] Bose, S. A review of superconductivity in nanostructures-from nanogranular films to anti-dot arrays. Supercond. Sci. Technol. 36, 063003 (2023).

[37] Tinkham, M., Introduction to Superconductivity (McGraw-Hill International Edition, Singapore, 1996).

[38] Iansiti, M., Tinkham, M., Johnson, A. T., Smith, W. F. & Lobb, C. J. Charging effects and quantum properties of small superconducting tunnel junctions. Phys. Rev. B 39, 6465 (1989).

[39] Raychaudhuri, P. & Dutta, S. Phase fluctuations in conventional superconductors. J. Phys. Condens. Matter. 34, 083001 (2022).

[40] Beloborodov, I. S., Lopatin, A. V., Vinokur, V. M. & Efetov, K. B. Granular electronic systems. Rev. Mod. Phys. 79(2), 469-518 (2007).

[41] Yadav, S., Aloysius, R. P., Gupta, G. & Sahoo, S. Granularity mediated multiple reentrances with negative magnetoresistance in disordered TiN thin films. Sci. Rep. 13, 22701 (2023).

[42] Parab, P., Bagwe, V., Chalke, B., Muthurajan, H., Raychaudhuri, P. & Bose, S. Superconductivity in immiscible Nb–Cu nanocomposite films. Sci. Technol. 30, 055005 (2017).

[43] Postolova, S. V., Mironov, A. Y., Baklanov, M. R., Vinokur, V. M. & Baturina, T. I. Reentrant resistive behavior and dimensional crossover in disordered superconducting TiN films. Sci. Rep. 7, 1718 (2017).

[44] Goldman, A. M. Superconductor-insulator transitions. Int. J. Mod. Phys. B 24, 4081–4101 (2010).

[45] Del Maestro, A., Rosenow, B., Müller, M. & Sachdev, S. Infinite randomness fixed point of the superconductor-metal quantum phase transition. Phys. Rev. Lett. 101, 035701 (2008).

[46] Kovács, I. A. & Iglói, F. Renormalization group study of the two-dimensional random transverse-field Ising model. Phys. Rev. B 82, 054437 (2010).

[47] Pracht, U. S., Bachar, N., Benfatto, L., Deutscher, G., Farber, E., Dressel, M. and Scheffler, M. Enhanced Cooper pairing versus suppressed phase coherence shaping the superconducting dome in coupled aluminum nanograins. Phys. Rev. B 93, 100503(R) (2016).

[48] Bachar, N. & Moshe, A. G. From a superconductor to a Mott insulator: The case of granular aluminium, Phys. C: Supercond. Appl. 614, 1354359 (2023).

[49] Kumar, S., Kumar, C., Jesudasan, J., Bagwe, V., Raychaudhuri, P. and Bose, S. A two-coil mutual inductance technique to study matching effect in disordered NbN thin films. Appl. Phys. Lett. 103, 262601 (2013).

# Acknowledgements

SB acknowledges Department of Science and Technology (DST)- Nanomission (Grant No.: DST/NM/TUE/QM-8/2019(G)/3) and Department of Atomic Energy (DAE), Government of India (UID: RCE 4002). We also thank the electron microscopy facility of TIFR, Mumbai for the morphological characterization of the $Nb_{2.5}Sn$ thin films.

# Author Contribution Statement

M.P. conducted the experiments, performed the data analysis, and interpreted the results. S.B. conceptualized the study and supervised the project. Both authors contributed to the preparation of the manuscript.

# Competing interests

Submission of a competing interests statement is required for all content of the journal.